\documentclass[
  aps,
  prl,
  reprint,
  superscriptaddress,
  amsmath,
  amssymb
]{revtex4-2}

\usepackage{graphicx}
\usepackage{bm}
\usepackage{tikz}
\usepackage[hidelinks]{hyperref}

\newcommand{\eps}{\epsilon}
\newcommand{\dd}{\mathrm{d}}
\DeclareMathOperator{\Trop}{Trop}
\DeclareMathOperator{\Newt}{Newt}
\DeclareMathOperator{\relint}{relint}

\begin{document}

\title{The Tropical Subtraction Scheme}

\author{Giulio Salvatori}
\affiliation{School of Natural Sciences, Institute for Advanced Study, Princeton, NJ 08540, USA}

\begin{abstract}
We report a new method to evaluate Euclidean Feynman integrals in dimensional regularization via tropical geometry, avoiding integration by parts identities and differential equations. 
The method consists of expanding the integral in terms of \emph{locally finite} integrals which can be expanded in the dimensional regulator under the integral sign. It substantially extends a previous approach, which was limited to integrals satisfying a certain geometric property.
As a cutting edge application we apply our method to evaluate the four-loop planar massless box ladder with one off-shell leg through the finite part in terms of Goncharov polylogarithms.

\end{abstract}

\maketitle

\section{Introduction}
Multiloop Feynman integrals are indispensable for precision predictions
in quantum field theory, yet their evaluation remains a major
computational bottleneck. The standard strategy reduces large families
of integrals to a basis of master integrals using integration-by-parts
(IBP) identities and subsequently determines the masters through
differential equations (DEs)~\cite{ChetyrkinTkachov1981,Laporta2000,Henn2013}.
At high loop orders, both the reduction and the construction and
solution of the differential equations can become prohibitively
expensive. This motivates approaches that evaluate the desired integrals
directly in Feynman parameters, without first reducing them to master
integrals and computing differential equations. 

A route toward this goal was proposed in
Ref.~\cite{Salvatori2024}, where tropical geometry organizes the
singular regions of an Euler integral into a finite collection of
cones or, equivalently, faces of a Newton polytope. Counterterms associated with these cones expose the poles in
the dimensional regulator $\eps$ as lower-dimensional integrals,
while producing a \emph{locally finite} remainder, whose $\eps$
expansion can be performed under the integration sign. The strategy is implemented automatically in
Ref.~\cite{GirouxMizeraSalvatori2026}.
The locally finite integrals can be integrated using the powerful method of direct integration, proposed in Ref.~\cite{Brown2009} and implemented in Ref.~\cite{Panzer2015}. Recently, new efficient implementations have been released in Refs. \cite{KardosMochSchnetz2026} and ~\cite{GirouxMizeraSalvatori2026}.
Crucial to the subtraction approach is the use of regularized integration, also called shuffle regularization in the context of Goncharov polylogs: counterterms are divergent but they can be integrated individually, discarding divergent contributions systematically, with the finite remainders summing to the correct result. This is done automatically in \textsc{HyperInt}~\cite{Panzer2015} and in its heirs. 

The principal limitation of this method,
however, was a geometric restriction on the choice of counterterms used to produce the locally finite expansion. In ~\cite{Salvatori2024} the counterterms are built via tropical geometry, using the \emph{initial forms} of the original Euler integrand and multiplying them by damping functions $v_\rho$ which guarantee the local finiteness of the renormalized integrand. 
The existence of such damping functions requires the Euler integral to satisfy a certain geometric property. 
When that property fails, the original prescription requires
preliminary Nilsson--Passare analytic continuation
\cite{NilssonPassare2013,Salvatori2024}, which is a computational bottleneck; moreover, the damping functions $v_\rho$
may destroy linear reducibility of the original integral and hence integration in terms of
multiple polylogarithms.

In this Letter we remove this limitation and establish two
complementary subtraction formulae. First, we construct a
locally finite expansion for \emph{every} Euler integral, provided that it is at most logarithmically divergent and admits 
a Euclidean region. This is achieved by proving that suitable damping functions can always
be chosen, without requiring the geometric property of
Ref.~\cite{Salvatori2024}. Second, we show that the resulting formula is actually equivalent to the same subtraction with all damping functions set to $1$, up to terms that integrate to zero (in regularized integration). 
This is inspired by a well-known phenomenon happening in the Method of Regions~\cite{BenekeSmirnov1998,Jantzen2011}, where series expansions of an Euler integrand are integrated beyond their domain of convergence, and yet they combine to give the correct result.
Removing the damping functions has an additional benefit: the counterterms become scaleless and thus integrate to zero, collapsing the result to the particularly elegant formula \eqref{eq:undamped-subtraction-formula}.

For an elementary illustration of the subtraction formulae,
consider the one-dimensional integral
\begin{equation}
  \label{eq:one-dimensional-example}
  \begin{aligned}
  I(\eps)
  &=\int_0^\infty\frac{\dd x}{x}
    \left(\frac{x}{1+x}\right)^\eps
    \left(\frac{1}{1+x}\right)^\eps\\
  &=\frac{\Gamma(\eps)^2}{\Gamma(2\eps)},
    \qquad \operatorname{Re}\eps>0.
  \end{aligned}
\end{equation}
At $\eps=0$, both endpoints are logarithmically divergent, with
initial forms $x^\eps$ at $x=0$ and $x^{-\eps}$ at $x=\infty$.
The sharp cutoffs $v_-(x)=\theta(1-x)$ and
$v_+(x)=\theta(x-1)$, where $\theta$ is the Heaviside function,
give the locally finite formula
\begin{equation*}
  \label{eq:one-dimensional-finite}
  \resizebox{0.98\columnwidth}{!}{$\displaystyle I(\eps)=\frac2\eps+\int_0^\infty\frac{\dd x}{x}\Bigl[\frac{x^\eps}{(1+x)^{2\eps}}-\theta(1-x)x^\eps-\theta(x-1)x^{-\eps}\Bigr].$}
\end{equation*}
Each endpoint contributes $1/\eps$. The remaining integral can be expanded in $\epsilon$ at the integrand level.
Setting both $v$-functions to $1$ and dropping the scaleless integrals $x^{\pm \epsilon}$ instead gives
\begin{equation}
  \label{eq:one-dimensional-undamped}
  \displaystyle \tau_\eps I(\eps)=\frac2\eps+\operatorname{Reg}\int_0^\infty\frac{\dd x}{x}\,\tau_\eps\left[\frac{x^\eps}{(1+x)^{2\eps}}\right].
\end{equation}
Here $\tau_\eps$ denotes expansion about $\eps=0$. For each coefficient,
$\operatorname{Reg}$ takes the difference of the endpoint constant
terms of a primitive.
We immediately get to
\begin{equation}
  \label{eq:one-dimensional-expansion}
  I(\eps)=\frac2\eps-\frac{\pi^2}{3}\eps
          +4\zeta(3)\eps^2+\mathcal O(\eps^3).
\end{equation}

As a demonstration of the power of the new subtraction formula, we evaluate analytically the planar massless box ladder with one off-shell leg at four loops, a result beyond the state-of-the art for the differential equations method. 

\emph{Relationship to previous work.---}

In Ref.~\cite{Arkani_Hamed_2022} a formula for the leading pole in $\epsilon$ of an Euler integral is given, it matches the leading part of our own. In Ref.~\cite{hillman2023subtractionschemefeynmanintegrals} a geometrical subtraction scheme was proposed for infrared finite Feynman integrals. 

Earlier strategies to evaluate divergent Feynman integrals through their parametric presentation were given in \cite{Panzer:2014gra}, using regularization and integration by parts techniques. 

Recently, another approach to the direct parametric integration of
divergent Feynman integrals was presented in
Ref.~\cite{CesingerEtAl2026}. The authors describe in detail a recursive
prescription (the fibration method), and report a more efficient
prescription (the facet method), also based on the facets of the Newton
polytope. The latter involves enumerating admissible sets of divergent
facets, and the resulting representation may coincide with our
formula \eqref{eq:undamped-subtraction-formula}. Since the precise details of this method and the
characterization of these admissible sets is deferred to a forthcoming publication,
their correspondence with the cones of the divergent fan used to organize
counterterms here and in Ref.~\cite{Salvatori2024} remains to be established.

\section{Setup}
\label{sec:setup}

\emph{Euler integrals and Newton polytopes.---}
After fixing any overall projective scale, we consider Euler
integrals of the form
\begin{equation}
  \label{eq:euler-integral}
  \begin{aligned}
  I(\eps)&=\int_{\mathbb R_{>0}^n}\frac{\dd\alpha}{\alpha}\,
           \mathcal I(\alpha;\eps),\\
  \mathcal I(\alpha;\eps)
    &=\alpha^{\nu(\eps)}
      \prod_{a=1}^m P_a(\alpha)^{-c_a(\eps)}.
  \end{aligned}
\end{equation}
Here $\dd\alpha/\alpha=\prod_{i=1}^n\dd\alpha_i/\alpha_i$ and
$\alpha^\nu=\prod_i\alpha_i^{\nu_i}$. The exponents are affine in
$\eps$ and real at $\eps=0$. Each
$P_a(\alpha)=\sum_{b\in A_a}p_{a,b}\alpha^b$ is a Laurent polynomial
with finite support $A_a\subset\mathbb Z^n$ and positive
coefficients $p_{a,b}$. Outside a domain of absolute convergence,
$I$ is understood by meromorphic continuation in the exponent
parameters. Following Ref.~\cite{Salvatori2024}, define
\begin{equation}
  \label{eq:newton-polytope}
  \begin{aligned}
  \Newt P_a&=\operatorname{conv} A_a,\\
  \Newt\mathcal I
    &=\Newt\!\left(\prod_aP_a\right)
      =\sum_a\Newt P_a,
  \end{aligned}
\end{equation}
where the last sum is a Minkowski sum. This polytope depends on
the polynomial supports, and not on the exponent parameters.
We assume it to be top dimensional,
$\dim\Newt\mathcal I=n$.
Its outer normal fan is denoted by $\Sigma$. A cone $\sigma \in \Sigma$ dual to a
face consists of the directions $\rho$ for which the linear functional $\rho \cdot ()$ attains its maximum over the polytope  on that entire face. These cones cover $\mathbb R^n$,
are closed under taking faces, and intersect along common faces.
The fan $\Sigma$ refines the normal fan of each $P_a$.

\emph{Tropicalization and initial forms.---}
For a direction $q\in\mathbb R^n$, define
\begin{equation}
  \label{eq:tropicalization}
  \begin{aligned}
  \Trop P_a(q)&=\max_{b\in A_a}b\cdot q,\\
  \Trop\mathcal I(q;\eps)
    &=\nu(\eps)\cdot q
      -\sum_a c_a(\eps)\Trop P_a(q).
  \end{aligned}
\end{equation}
The initial forms retain the monomials attaining these maxima:
\begin{equation}
  \label{eq:initial-forms}
  \begin{aligned}
  P_a|_q(\alpha)
    &=\sum_{\substack{b\in A_a\\
                      b\cdot q=\Trop P_a(q)}}
       p_{a,b}\alpha^b,\\
  \mathcal I|_q(\alpha;\eps)
    &=\alpha^{\nu(\eps)}
      \prod_a\bigl(P_a|_q(\alpha)\bigr)^{-c_a(\eps)}.
  \end{aligned}
\end{equation}
Thus the original monomial $\alpha^{\nu(\eps)}$ is retained.
The sign convention is fixed by the scaling limit
\begin{equation}
  \label{eq:initial-scaling}
  \mathcal I|_q(\alpha;\eps)
  =\lim_{t\to0^+}t^{\Trop\mathcal I(q;\eps)}
    \mathcal I(\alpha t^{-q};\eps),
\end{equation}
where $(\alpha t^{-q})_i=\alpha_i t^{-q_i}$.
The tropicalization is linear on each cone of $\Sigma$, and the
initial form is constant as $q$ varies in its relative interior.
For such a cone $\sigma$, we therefore write
$\mathcal I|_\sigma=\mathcal I|_q$ with
$q\in\relint\sigma$. In particular,
$\mathcal I|_{\mathbf0}=\mathcal I$.

\emph{Divergent fan and simplicial refinement.---}
We consider at most logarithmic divergences at $\eps=0$, namely
\begin{equation}
  \label{eq:logarithmic-divergences}
  \Trop\mathcal I(q;0)\le0
  \qquad\text{for all }q\in\mathbb R^n.
\end{equation}
The divergent subfan is
\begin{equation}
  \label{eq:divergent-fan}
  \Sigma^{\mathrm{div}}
  =\{\sigma\in\Sigma:
       \Trop\mathcal I(q;0)=0\text{ for all }q\in\sigma\},
\end{equation}
including the zero cone. Its support is the zero locus of
$\Trop\mathcal I(\cdot;0)$; its nonzero rays describe logarithmic
boundary singularities.
A \emph{simplicial refinement} $\overline{\Sigma}$ is a fan with
the same support as $\Sigma$, such that every cone of
$\overline{\Sigma}$ lies in a cone of $\Sigma$ and is generated
by linearly independent rays. Equivalently, it subdivides the
cones of $\Sigma$ into simplicial cones, and agree on common
faces. We fix such a refinement and denote its divergent subfan by
\begin{equation}
  \label{eq:refined-divergent-fan}
  \overline{\Sigma}^{\mathrm{div}}
  =\{\sigma\in\overline{\Sigma}:
       \Trop\mathcal I(q;0)=0\text{ for all }q\in\sigma\}.
\end{equation}
It refines $\Sigma^{\mathrm{div}}$ without changing its support.
Initial forms on $\overline{\Sigma}$ are defined by the same
relative-interior prescription. We denote rays by chosen nonzero
generators $\rho$; a simplicial cone is divergent precisely when
all its generating rays satisfy $\Trop\mathcal I(\rho;0)=0$.

\emph{Local finiteness.---}
Let $\tau_\eps$ denote expansion at $\eps=0$, and let
$\mathcal J(\alpha;\eps)$ be an Euler integrand analytic in $\eps$ there,
with $\tau_\eps\mathcal J=\sum_{k\ge0}\eps^k\mathcal J_k$.
We call $\mathcal J$ \emph{locally finite} if its Taylor expansion
can be integrated term by term,
\begin{equation}
  \label{eq:local-finiteness}
  \tau_\eps\int\frac{\dd\alpha}{\alpha}\,\mathcal J
  =\int\frac{\dd\alpha}{\alpha}\,\tau_\eps\mathcal J,
\end{equation}
with every coefficient $\mathcal J_k$ absolutely integrable on
$\mathbb R_{>0}^n$~\cite{Salvatori2024}.
A bound by an integrable function, uniform in a complex
neighborhood of $\eps=0$, is sufficient to justify this
interchange. We stress that local finiteness is stronger than
the absence of poles in the integrated result.

\emph{Regularized integration.---}
We use endpoint finite parts, which realize shuffle regularization
for hyperlogarithms~\cite[Sec.~2.3]{Panzer2015}.
Let $G(x)$ be a primitive of $g(x)\dd x/x$, so that
$x\,\partial_xG=g$, and suppose that $G$ admits asymptotic expansions
in powers of $x$ and $\log x$ at both endpoints. Define
\begin{equation}
  \label{eq:regularized-integration}
  \operatorname{Reg}\int_0^\infty g(x)\frac{\dd x}{x}
  :=\operatorname{CT}_{x\to\infty}G(x)-\operatorname{CT}_{x\to0}G(x).
\end{equation}
Here $\operatorname{CT}$ extracts the coefficient of
$x^0(\log x)^0$, with logarithms normalized at $x=1$.
The additive constant in $G$ cancels, and the prescription agrees
with ordinary integration whenever the latter converges
absolutely. For several variables, fix a coordinate order
$\eta=(\eta_1,\ldots,\eta_n)$. The operation
$\operatorname{Reg}_\eta$ applies
Eq.~\eqref{eq:regularized-integration} first in
$\alpha_{\eta_1}$, then in $\alpha_{\eta_2}$, and so on, keeping
the remaining variables as parameters. The order is part of the
prescription. Throughout, expansion in $\eps$ precedes
regularization: $\operatorname{Reg}_\eta$ acts coefficient by
coefficient on $\tau_\eps\mathcal J$.

\section{Subtraction Formulae}
\label{sec:subtraction-formulae}

Given a subspace $W \subseteq \mathbb{R}^n$, we can decompose $\mathbb{R}^n=W+S$ in many ways.
In the following it will be crucial to work with a specific complement associated
to an order $\eta$ of the variables on $\mathbb{R}^n$. We use the same procedure implemented in \textsc{SubTropica} \cite{GirouxMizeraSalvatori2026}, but we flip convention to make proofs more readable. 

For a cone $\sigma$, scan the coordinate
functionals from last to first in $\eta$, retaining each one
whose restriction to $W_\sigma=\operatorname{Span}\sigma$ increases the rank.
Denote the retained indices by $J_\sigma^c$ and their complement by
$J_\sigma$. They define
\begin{equation}
  \label{eq:coordinate-sections}
  V_\sigma=\{\alpha>0:\alpha_j=1,\ j\in J_\sigma^c\},
  \qquad \eta_\sigma=\eta|_{J_\sigma}.
\end{equation}
The completion of $W_\sigma$ is $S_\sigma=\log V_\sigma$.

We write $\alpha_\sigma$ for a point of $V_\sigma$ and
$\dd\alpha_{J_\sigma}/\alpha_{J_\sigma}$ for its canonical $d\log$ measure.
Let $\Pi_\sigma$ project onto $\log V_\sigma$ along
$\operatorname{Span}\sigma$.
For a simplicial cone $\sigma$, every bulk point has a unique
decomposition $\alpha=\alpha_\sigma
\prod_{\rho\in\operatorname{Rays}\sigma}t_\rho^{-\rho}$, where
$\alpha_\sigma=\exp(\Pi_\sigma\log\alpha)\in V_\sigma$
and $t_\rho>0$. For a function $J(\alpha_\sigma;\eps)$ defined on
$V_\sigma$, we use $J(\alpha;\eps)$ to denote its homogeneous
extension to the bulk:
\begin{equation}
  \label{eq:homogeneous-extension}
  J(\alpha;\eps)
  :=\prod_{\rho\in\operatorname{Rays}\sigma}
  t_\rho^{-\Trop\mathcal I(\rho;\eps)}
  J(\alpha_\sigma;\eps).
\end{equation}
In particular, the homogeneous extension of the initial form
$\mathcal I|_\sigma(\alpha_\sigma;\eps)$ is precisely
$\mathcal I|_\sigma(\alpha;\eps)$.
The sections $V_\sigma$ are such that if $\sigma \subseteq \tau$ then,
\begin{align}
    \Pi_\tau \Pi_\sigma = \Pi_\sigma \Pi_\tau = \Pi_\tau,
    \label{eq:coherence}
\end{align}

For any divergent cone, define the normal coefficient by
\begin{equation}
  \label{eq:cone-volume}
  \operatorname{Vol}(\sigma)
  =\int_\sigma e^{\Trop\mathcal I(u;\eps)}
    \prod_{j\in J_\sigma^c}\dd u_j,
\end{equation}
using positive Lebesgue measure in the selected coordinates on
$\operatorname{Span}\sigma$, and set
$\operatorname{Vol}(\mathbf0)=1$.
The integral converges when
$\operatorname{Re}\Trop\mathcal I(u;\eps)<0$ for
$u\in \sigma\setminus\{0\}$; elsewhere it denotes meromorphic
continuation in the Euler exponents. Normal integration is
performed before expansion in $\eps$.
For a simplicial cone $\sigma$, let $\rho^\sigma$ be the matrix
whose columns are its ray generators. Then
\begin{equation}
  \label{eq:simplicial-cone-volume}
  \operatorname{Vol}(\sigma)
  =\left|\det\rho^\sigma_{J_\sigma^c}\right|
    \prod_{\rho\in\operatorname{Rays}\sigma}
    \frac{1}{-\Trop\mathcal I(\rho;\eps)}.
\end{equation}
We assume that the divergent ray degrees appearing here are
not identically zero along the chosen regulator curve.

\emph{The locally finite formula.---}
On $\overline{\Sigma}^{\mathrm{div}}$, a choice of damping
functions always exists. For a ray $\rho$, let $k$ be its last
nonzero coordinate in the order $\eta$ and set
\begin{equation}
  \label{eq:sharp-damping-functions}
  \begin{aligned}
  w_\rho&=(\rho)_k \bf{e}_k,
  & w_\rho\cdot\rho&=(\rho)_k^2>0,\\
  v_\rho(\alpha)
    &=\theta\!\left((\rho)_k\log\alpha_k\right),
  & v_\sigma&=\prod_{\rho\in\operatorname{Rays}\sigma}v_\rho,
  \end{aligned}
\end{equation}
where $\bf{e}_k$ is the $k$th coordinate vector.
In other words, $v_\rho$ is the indicator function of the halfspace
in $\mathbb{R}^n\setminus S_{\mathrm{Cone}(\rho)}$ containing $\rho$.
For an arbitrary Euler integrand $\mathcal I$, define the
renormalization map by
\begin{equation}
  \label{eq:sharp-face-density}
  \mathcal I^{\mathrm{ren}}=\sum_{\sigma\in\overline{\Sigma}^{\mathrm{div}}}(-1)^{\dim\sigma}v_\sigma\,\mathcal I|_\sigma.
\end{equation}
The integrand $\mathcal I^{\mathrm{ren}}$ is locally finite;
the proof is deferred to Appendix~\ref{app:appendix}.

We introduce the shorthand
$\mathcal I_\sigma^{\mathrm{ren}}(\alpha_\sigma;\eps)
:=\bigl(\mathcal I|_\sigma(\alpha_\sigma;\eps)\bigr)^{\mathrm{ren}}$
for this same renormalization map applied to the initial form
thought of as an Euler integrand on $V_\sigma$, using the surviving variables and order $\eta_\sigma$.
The renormalization map is then inverted in terms of the homogeneous extensions of these renormalized integrands,
\begin{equation}
  \label{eq:reconstruction}
  \mathcal I(\alpha;\eps)
  =\sum_{\sigma\in\overline{\Sigma}^{\mathrm{div}}}
  \chi_\sigma(\alpha)\,\mathcal I_\sigma^{\mathrm{ren}}(\alpha;\eps).
\end{equation}
Here the cone indicator is given, in terms of the bulk variables
and the normal coordinates introduced above, by
\begin{equation}
  \label{eq:cone-indicator}
  \begin{gathered}
  \resizebox{0.9\columnwidth}{!}{$\displaystyle
    \chi_\sigma(\alpha)=\mathbf 1_{\{\log\alpha-\Pi_\sigma\log\alpha\in\sigma\}}
    =\prod_{\rho\in\operatorname{Rays}\sigma}\theta(-\log t_\rho)
  $}\\
  \chi_{\mathbf0}=1.
  \end{gathered}
\end{equation}

The identity Eq.~\eqref{eq:reconstruction} holds almost everywhere.
Integrating each side gives 
\begin{equation}
  \label{eq:sharp-subtraction-formula}
  \boxed{I(\eps)=\sum_{\sigma\in\overline{\Sigma}^{\mathrm{div}}}\operatorname{Vol}(\sigma)\int_{V_\sigma}\frac{\dd\alpha_{J_\sigma}}{\alpha_{J_\sigma}}\,\mathcal I_\sigma^{\mathrm{ren}}(\alpha_\sigma;\eps).}
\end{equation}
All poles are contained in the cone coefficients; the remaining
integrals are locally finite, so we can apply the Taylor expansion $\tau_\epsilon$ under integral sign.

\emph{The undamped formula.---}
Using $1=\theta(x)+\theta(-x)$, we obtain the exact
decomposition
\begin{equation}
  \label{eq:undamping-decomposition}
  \mathcal I^{\mathrm{ren}}=\mathcal I^{\mathrm{undamp}}+\mathcal R,
\end{equation}
where, on the simplicial refinement $\overline{\Sigma}^{\mathrm{div}}$,
\begin{equation}
  \label{eq:undamped-density}
  \mathcal I^{\mathrm{undamp}}
  =\sum_{\sigma\in\overline{\Sigma}^{\mathrm{div}}}
  (-1)^{\dim\sigma}\mathcal I|_\sigma,
\end{equation}
and
\begin{equation}
  \label{eq:undamping-remainder}
  \mathcal R=\sum_{\substack{\sigma\in\overline{\Sigma}^{\mathrm{div}}\\\sigma\ne\mathbf0}}
  (-1)^{\dim\sigma+1}(1-v_\sigma)\,\mathcal I|_\sigma.
\end{equation}
The crucial result is that each coefficient of the series $\tau_\epsilon \mathcal{R}$ vanishes under regularized integration with respect to the order $\eta$.
\begin{equation}
  \label{eq:vanishing-remainder}
  \operatorname{Reg}_\eta
  \int_{\mathbb R_{>0}^n}\frac{\dd\alpha}{\alpha}\,
  \tau_\eps\mathcal R=0.
\end{equation}
It turns out that the nonzero-cone terms in Eq.~\eqref{eq:undamped-density} also have vanishing regularized integrals, order by order in $\epsilon$. Intuitively, these have lower dimensional Newton polytopes and thus vanish in dimensional regularization. The subtlety is that this familiar argument is usually invoked \emph{before} expanding in $\epsilon$, while here we have already expanded. A proof is given in the appendix.
Refinement cones of smaller dimension than their smallest containing cone in the original fan contribute scaleless integrals and vanish for the same reason. The remaining cones have the same span and section as that original cone, and their volumes add to its volume.

We apply these moves on each of the renormalized integrands appearing in \eqref{eq:sharp-subtraction-formula}, 
and recombine the cones refining $\Sigma^{\rm div}$, obtaining
{\small
\begin{equation}
  \label{eq:undamped-subtraction-formula}
  \resizebox{0.98\columnwidth}{!}{$\displaystyle\boxed{\tau_\eps I(\eps)=\sum_{\sigma\in\Sigma^{\mathrm{div}}}\operatorname{Vol}(\sigma)\operatorname{Reg}_{\eta_\sigma}\int_{V_\sigma}\frac{\dd\alpha_{J_\sigma}}{\alpha_{J_\sigma}}\,\tau_\eps\mathcal I|_\sigma(\alpha_\sigma;\eps).}$}
\end{equation}
}
This is an identity of formal Laurent series. Recall that $\mathrm{Vol}(\sigma)$ is a Laurent polynomial in $\epsilon$ by the logarithmic divergences assumption.

\section{Example}
\label{sec:example}

Consider $P=(1+\alpha_1)(1+\alpha_2)+\alpha_3$ and the Euler integral
\begin{equation}
  \label{eq:example-integral}
  \begin{aligned}
  I_1(\eps)&=\int_{\mathbb R_{>0}^3}
    \frac{\dd\alpha_1\,\dd\alpha_2\,\dd\alpha_3}
         {\alpha_1\alpha_2\alpha_3}\,
    \mathcal I(\alpha;\eps),\\
  \mathcal I(\alpha;\eps)
    &=\frac{\alpha_3}{P}
      \left[
      \frac{\alpha_1\alpha_2\alpha_3(1+\alpha_2+\alpha_3)}
           {P^4}\right]^\eps.
  \end{aligned}
\end{equation}
For $\operatorname{Re}\eps>0$, its exact value is
\begin{equation}
  \label{eq:example-gamma}
  I_1(\eps)=\frac{2}{\eps^3}
  \frac{\Gamma(1+\eps)^5\Gamma(1+3\eps)}
       {\Gamma(1+4\eps)\Gamma(1+2\eps)^2}.
\end{equation}

The divergent rays of the common normal fan of $P$ and
$1+\alpha_2+\alpha_3$ are
\begin{equation}
  \label{eq:example-rays}
  \begin{aligned}
  \rho_1&=(-1,0,0),& \rho_2&=(0,-1,0),\\
  \rho_3&=(1,0,1),& \rho_4&=(0,1,1).
  \end{aligned}
\end{equation}
Writing $\sigma_i=\operatorname{Cone}(\rho_i)$,
$\sigma_{ij}=\operatorname{Cone}(\rho_i,\rho_j)$, and
$\sigma_{1234}
=\operatorname{Cone}(\rho_1,\rho_2,\rho_3,\rho_4)$, we have
\begin{equation}
  \label{eq:example-divergent-fan}
  \begin{aligned}
  \Sigma^{\mathrm{div}}=\{\,\mathbf0,\sigma_1,\sigma_2,\sigma_3,\sigma_4,
                          \sigma_{12},\sigma_{14},
                           \sigma_{23},\sigma_{34},\sigma_{1234}\,\}.
  \end{aligned}
\end{equation}
The unique maximal cone $\sigma_{1234}$ is three-dimensional and
nonsimplicial. Fix $\eta=(1,3,2)$, so the integrations proceed
in $\alpha_1$, then $\alpha_3$, then $\alpha_2$.
Table~\ref{tab:example-initial-forms} gives the initial forms,
coordinate sections, and volumes.

\begin{table}[t]
  \caption{Initial forms and cone volumes for
  Eq.~\eqref{eq:example-integral}.
  Every entry in the second column is multiplied by
  $\alpha^\nu=\alpha_1^\eps\alpha_2^\eps\alpha_3^{1+\eps}$
  to recover the full initial form.
  The indices $J_\tau^c$ specify the coordinates fixed to $1$
  on $V_\tau$; each section inherits the order $(1,3,2)$.}
  \label{tab:example-initial-forms}
  \small
  \setlength{\tabcolsep}{3pt}
  \renewcommand{\arraystretch}{1.65}
  \begin{ruledtabular}
  \begin{tabular}{cccc}
  $\tau$ & $\mathcal I|_\tau(\alpha;\eps)/\alpha^\nu$
         & $J_\tau^c$ & $\operatorname{Vol}(\tau)$\\
  \hline
  $\mathbf0$
    & $\dfrac{(1+\alpha_2+\alpha_3)^\eps}{P^{1+4\eps}}$
    & $\varnothing$ & $1$\\
  $\sigma_1$
    & $(1+\alpha_2+\alpha_3)^{-1-3\eps}$
    & $\{1\}$ & $\eps^{-1}$\\
  $\sigma_2$
    & $\dfrac{(1+\alpha_3)^\eps}
             {(1+\alpha_1+\alpha_3)^{1+4\eps}}$
    & $\{2\}$ & $\eps^{-1}$\\
  $\sigma_3$
    & $\dfrac{\alpha_3^\eps}
             {(\alpha_1+\alpha_1\alpha_2+\alpha_3)^{1+4\eps}}$
    & $\{3\}$ & $\eps^{-1}$\\
  $\sigma_4$
    & $\dfrac{(\alpha_2+\alpha_3)^\eps}
             {(\alpha_2+\alpha_1\alpha_2+\alpha_3)^{1+4\eps}}$
    & $\{2\}$ & $\eps^{-1}$\\
  $\sigma_{12}$
    & $(1+\alpha_3)^{-1-3\eps}$
    & $\{1,2\}$ & $\eps^{-2}$\\
  $\sigma_{14}$
    & $(\alpha_2+\alpha_3)^{-1-3\eps}$
    & $\{1,2\}$ & $\eps^{-2}$\\
  $\sigma_{23}$
    & $\dfrac{\alpha_3^\eps}{(\alpha_1+\alpha_3)^{1+4\eps}}$
    & $\{2,3\}$ & $\eps^{-2}$\\
  $\sigma_{34}$
    & $\dfrac{\alpha_3^\eps}{(\alpha_1\alpha_2+\alpha_3)^{1+4\eps}}$
    & $\{2,3\}$ & $\eps^{-2}$\\
  $\sigma_{1234}$
    & $\alpha_3^{-1-3\eps}$
    & $\{1,2,3\}$ & $2\eps^{-3}$
  \end{tabular}
  \end{ruledtabular}
\end{table}

The undamped formula is
\begin{equation}
  \label{eq:example-assembled}
  \resizebox{0.98\columnwidth}{!}{$\displaystyle
  \begin{aligned}
  \tau_\eps I_1(\eps)
  &=\operatorname{Reg}_{\eta}
      \int_{V_{\mathbf0}}\frac{\dd\alpha}{\alpha}\,
      \tau_\eps\mathcal I|_{\mathbf0}(\alpha;\eps)\\
  &+\sum_{i=1}^4\operatorname{Vol}(\sigma_i)
      \operatorname{Reg}_{\eta_{\sigma_i}}
      \int_{V_{\sigma_i}}\frac{\dd\alpha_{J_{\sigma_i}}}{\alpha_{J_{\sigma_i}}}\,
      \tau_\eps\mathcal I|_{\sigma_i}(\alpha_{\sigma_i};\eps)\\
  &+\sum_{ij\in\{12,14,23,34\}}\operatorname{Vol}(\sigma_{ij})
      \operatorname{Reg}_{\eta_{\sigma_{ij}}}
      \int_{V_{\sigma_{ij}}}\frac{\dd\alpha_{J_{\sigma_{ij}}}}{\alpha_{J_{\sigma_{ij}}}}\,
      \tau_\eps\mathcal I|_{\sigma_{ij}}(\alpha_{\sigma_{ij}};\eps)\\
  &+\operatorname{Vol}(\sigma_{1234})\,
      \tau_\eps\mathcal I|_{\sigma_{1234}}(\alpha_{\sigma_{1234}};\eps).
  \end{aligned}$}
\end{equation}
From which we can compute $\tau_\epsilon I_1(\epsilon)$. For example, only the zero-dimensional section $V_{\sigma_{1234}}$ contributes to the
leading pole. Since $\mathcal I|_{\sigma_{1234}}(1,1,1;\eps)=1$,
\begin{equation}
  \label{eq:example-leading-pole}
  [\eps^{-3}]I_1(\eps)
  =[\eps^{-3}]\operatorname{Vol}(\sigma_{1234})=2.
\end{equation}
The finite part receives several contibutions. The hardest is
\begin{equation}
  \label{eq:example-bulk-finite-part}
  \operatorname{Reg}_{(1,3,2)}
  \int_{\mathbb R_{>0}^3}
  \frac{\dd\alpha_1\,\dd\alpha_2\,\dd\alpha_3}
       {\alpha_1\alpha_2P}
  =\zeta(3).
\end{equation}
The lower-dimensional faces also contribute through
$1/\eps\times\eps$ and $1/\eps^2\times\eps^2$ terms:
the poles in their volumes multiply higher Taylor coefficients
of their regularized section integrals.
Including all these contributions, we obtain
\begin{equation}
  \label{eq:example-expansion}
  I_1(\eps)=\frac{2}{\eps^3}
    -\frac{10\zeta(2)}{\eps}
    +32\zeta(3)+\mathcal O(\eps).
\end{equation}
This agrees with the expansion of the $\Gamma$-function expression
in Eq.~\eqref{eq:example-gamma}.

\section{Applications}
\label{sec:applications}

\begin{figure}[t]
  \centering
\begin{tikzpicture}[
  x=0.8cm,
  y=0.8cm,
  line width=0.55pt,
  line cap=round,
  line join=round,
  every node/.style={font=\footnotesize,inner sep=1.5pt}
]
  \draw (0,1) -- (4,1);
  \draw (0,0) -- (4,0);
  \foreach \rung in {0,...,4} {
    \draw (\rung,0) -- (\rung,1);
    \fill (\rung,0) circle[radius=0.75pt];
    \fill (\rung,1) circle[radius=0.75pt];
  }
  \draw[line width=1.4pt] (0,1) -- (-0.55,1.55)
    node[above left] {$p_1^2\ne0$};
  \draw (4,1) -- (4.55,1.55)
    node[above right] {$p_2$};
  \draw (4,0) -- (4.55,-0.55)
    node[below right] {$p_3$};
  \draw (0,0) -- (-0.55,-0.55)
    node[below left] {$p_4$};
\end{tikzpicture}
  \caption{Four-loop planar box ladder evaluated in this work.
  All internal propagators are massless. The external momenta are
  labeled cyclically, with the off-shell leg $p_1^2\ne0$ drawn thicker
  and $p_2^2=p_3^2=p_4^2=0$.}
  \label{fig:box-ladders}
\end{figure}
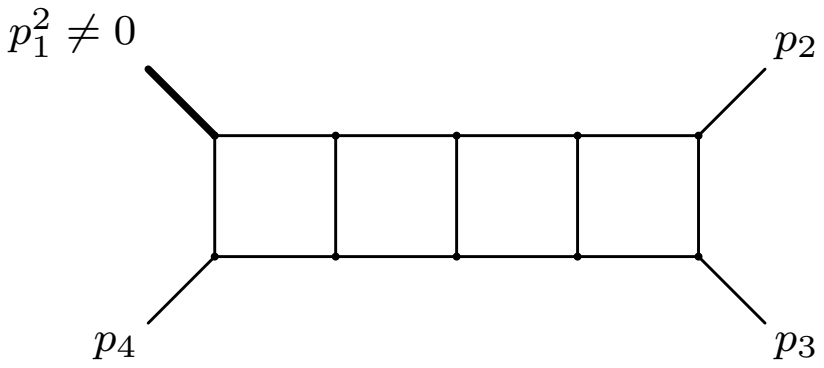

As an application, we computed the four-loop planar
massless box ladder shown in Fig.~\ref{fig:box-ladders}.
We evaluate the coefficients of its Laurent expansion in $\eps$ through the finite part 
in terms of Goncharov polylogarithms (GPLs).
All internal propagators are massless. Taking the external
momenta to be incoming, we impose $\sum_{i=1}^4p_i=0$ and
consider one off-shell leg, $p_1^2\ne0$, with
$p_2^2=p_3^2=p_4^2=0$.

For this ladder family, the highest loop order available in the literature through the finite part is at three loops, presented in Ref.~\cite{DiVita:2014pza}.
Differential equations for the maximal cut of the four-loop ladder with one off-shell leg were studied in four dimensions using $D$-module techniques in Ref.\cite{Henn:2023tbo}.

The analytic results are provided in supplementary material, with both human-facing and AI-facing
instructions for its retrieval. 
For the four-loop box, 768 cones contribute to the undamped
formula. Since this integral satisfies the geometric property of
Ref.~\cite{Salvatori2024}, the undamped formula can be generated
with \textsc{SubTropica}'s \texttt{STTropicalSubtraction}, which
produces both the coordinate sections $V_\sigma$ and the
initial forms $\mathcal I|_\sigma$.
The integrations were performed using a private version of
\textsc{HyperFLINT}. The results were checked against
\textsc{pySecDec}\cite{Borowka:2017idc} at three Euclidean kinematic points.

\section{Conclusion}

The main results of this paper are the locally finite subtraction
formula, Eq.~\eqref{eq:sharp-subtraction-formula}, and the undamped
subtraction formula, Eq.~\eqref{eq:undamped-subtraction-formula}.
The former provides a locally finite representation suitable for the
numerical evaluation of Euler and Feynman integrals, offering an
alternative to sector-decomposition methods~\cite{BognerWeinzierl2008}.
It would be interesting to explore the use of the tropical sampling technique from Refs.~\cite{Borinsky:2020rqs,Borinsky:2023jdv} for its numerical evaluation.
The latter enables their analytic evaluation without first performing
integration-by-parts reductions or solving differential
equations.

The undamped formula, Eq.~\eqref{eq:undamped-subtraction-formula},
substantially improves on the subtraction scheme of
Ref.~\cite{Salvatori2024}. It applies to Euler integrals with
polynomials with positive coefficients. 
In particular, it removes the geometric property
restriction of the previous scheme.

The undamped formula is especially useful when applied to linearly reducible integrals.
It allows us to evaluate their $\epsilon$ expansion directly in terms of Goncharov polylogarithms.
If an integral is not linearly reducible, a suitable change of
variables may restore linear reducibility. Although direct integration
with \textsc{HyperInt}~\cite{Panzer2015} is restricted to
hyperlogarithmic integrals, neither subtraction formula intrinsically
depends on that class of functions. We therefore expect the undamped
formula to benefit from progress in direct integration involving
elliptic polylogarithms and more general
functions~\cite{BroedelEtAl2019}.

A remaining restriction is that we have treated only integrals with
at most logarithmic divergences. Power-divergent integrals can
be reduced to the logarithmic case using Nilsson--Passare
analytic continuation~\cite{NilssonPassare2013,Salvatori2024}, but this would be 
a retreat.
We hope instead that our subtraction formulae extend directly to power
divergences, by retaining subleading terms in the Puiseux expansions
associated to the facet normals of the Newton polytope. 

Finally, an outstanding challenge identified in
Ref.~\cite{Salvatori2024} is the treatment of non-Euclidean Euler
integrals. When the defining polynomials have coefficients of
opposite signs, they may vanish inside the integration domain,
producing singularities invisible to the Newton polytope. This can spoil the local finiteness of the integrand in
Eq.~\eqref{eq:sharp-face-density} and hence the applicability of
Eq.~\eqref{eq:undamped-subtraction-formula}.
We expect it to be possible to diagnose and cure these problems by an analysis of the critical points
of the Euler integrand.


\section{acknowledgments}

We thank Sebastian Mizera, Mathieu Giroux and Vladimir Smirnov for discussions and collaborations on related topics. 

The author acknowledges the use of ChatGPT-6 Astra for coding,
computations, assistance with proofs and editing of the manuscript.

Funded by the European Union (ERC, UNIVERSE PLUS, 101118787).
Views and opinions expressed are however those of the authors only and
do not necessarily reflect those of the European Union or the European
Research Council Executive Agency. Neither the European Union nor the
granting authority can be held responsible for them.

\bibliography{references}


\appendix
\setcounter{secnumdepth}{1}

\section{}
\label{app:appendix}

We provide here the technical details of the proofs of the main results of this Letter.

\subsection{$\mathcal{I}^{\rm ren}$ is locally finite}

We begin by proving the local finiteness of Eq.~\eqref{eq:sharp-face-density}. 
The proof follows steps similar to those of the proof of the subtraction formula from \cite{Salvatori2024}: we use sector decomposition to reduce the problem to the local finiteness of sector integrals, we enumerate the counterterms which can contribute to a given sector, and group them into combinations that cancel each other's divergences.

\emph{Initial forms and tropicalization.---}
For $\sigma\in\overline{\Sigma}^{\mathrm{div}}$ and $q\ne0$,
there is a unique coface $\sigma'\supseteq\sigma$ in the full
fan $\overline{\Sigma}$ such that
$q\in\relint(\sigma'+\operatorname{Span}\sigma)$: the cones 
$\Pi_\sigma \sigma'$ form a complete quotient fan on $\log V_\sigma$, 
and adding $\operatorname{Span}\sigma$ extends
it to a complete fan on $\mathbb{R}^n$.
Writing $\sigma'=\operatorname{Cone}(\rho_1,\ldots,\rho_d)$,
$q\in\relint(\sigma'+\operatorname{Span}\sigma)$ is equivalent to
\begin{equation}
  \label{eq:appendix-coface-direction}
  \begin{aligned}
  q&=\sum_{i=1}^d\lambda_i\rho_i,\\
  \lambda_i&>0
  \quad\text{if }\rho_i\notin\operatorname{Rays}\sigma.
  \end{aligned}
\end{equation}
The coefficients on rays of $\sigma$ are unrestricted.
The initial polynomials are homogeneous along
$\operatorname{Span}\sigma$, so their further initial forms
depend only on the quotient direction. Consequently,
\begin{equation}
  \label{eq:appendix-initial-tropicalization}
  \begin{aligned}
  \left.(\mathcal I|_\sigma)\right|_q
    &=\mathcal I|_{\sigma'},\\
  \Trop(\mathcal I|_\sigma)(q;\eps)
    &=\sum_{i=1}^d\lambda_i\Trop\mathcal I(\rho_i;\eps).
  \end{aligned}
\end{equation}
At $\eps=0$, the rays of $\sigma$ contribute zero and every
other term is nonpositive. Hence
$\Trop(\mathcal I|_\sigma)(q;0)\le0$, with equality precisely
when $\sigma'\in\overline{\Sigma}^{\mathrm{div}}$.
If two cones $\sigma_1$ and $\sigma_2$ lead to the same cone 
$\sigma'$, the quantities on the right hand side of \eqref{eq:appendix-initial-tropicalization}
are identical. 

\emph{Sector decomposition.---}
Take a common refinement of $\overline{\Sigma}$, the normal
fans of all initial polynomials, and the cutoff hyperplanes
$w_\rho\cdot\log\alpha=0$, and subdivide it into simplicial
cones. Fix a full-dimensional cone
$C=\operatorname{Cone}(u_1,\ldots,u_n)$ and
$h$ in its interior $C^+$. For $\log\alpha\in\relint C$, each cutoff is
constant, with value $v_\sigma(e^h)$. Define
\begin{equation}
  \label{eq:appendix-singular-sum}
  \mathcal J^{\mathrm{sing}}
  =\sum_{\substack{
      \sigma\in\overline{\Sigma}^{\mathrm{div}}\\
      v_\sigma(e^h)=1\\
      \Trop(\mathcal I|_\sigma)(u_j;0)=0
      \text{ for some }j}}
    (-1)^{\dim\sigma}\mathcal I|_\sigma.
\end{equation}
Let us dissect the conditions on the summands. 
First, only $\sigma \in \overline{\Sigma}^{\rm div}$ appear in $\mathcal{I}^{\rm ren}$. 
The tropicalizations of all initial forms are linear on $C$, because it 
is a cone of a common refinement.
So the third condition excludes counterterms that are locally finite
over the sector. 
The second condition excludes counterterms that are zero in the interior of the sector
due to the damping function. The values of the cutoffs on the boundary
do not change the integral over $C$. 

\emph{Grouping the singular terms.---}
Fix $q\ne 0$ in $C$. Group the terms of
$\mathcal J^{\mathrm{sing}}$ with
$\Trop(\mathcal I|_\sigma)(q;0)=0$ by their divergent coface
$\sigma'$. Within each group, the quantities on the right hand 
side of \eqref{eq:appendix-initial-tropicalization}
are identical and can be collected. 
For $\sigma'=\operatorname{Cone}(\rho_1,\ldots,\rho_d)$ and
$q=\sum_i\lambda_i\rho_i$, a face $\sigma\subseteq\sigma'$
contributes precisely when $v_\sigma(e^h)=1$ and
$\lambda_i>0$ for every ray of $\sigma'$ absent from $\sigma$.
The coefficient of the common initial form therefore factorizes:
\begin{equation}
  \label{eq:appendix-leading-product}
  \begin{aligned}
  &\sum_{\sigma\subseteq\sigma'}(-1)^{\dim\sigma}
    v_\sigma(e^h)
    \prod_{\rho_i\notin\operatorname{Rays}\sigma}
      \theta(\lambda_i)\\
  &\qquad=
    \prod_{i=1}^d
      \bigl[\theta(\lambda_i)-v_{\rho_i}(e^h)\bigr].
  \end{aligned}
\end{equation}
The sum runs over all faces of $\sigma'$, including the zero
cone, and the product on the left runs over its omitted rays.
Here $\theta(0)=0$: a ray with $\lambda_i=0$ must belong to
$\sigma$ to contribute.

At this point we make use of the special choice of sections $V_\sigma$, dictated
by the ordering $\eta$.

Let $k$ be the last integer with respect to $\eta$ such that $\lambda_i (\rho_i)_k \ne 0$
for some $i$. It exists, because $q \ne 0$ and $(q)_k = \sum_i \lambda_i (\rho_i)_k $.
If for some $i$ $\lambda_i (\rho_i)_k \ne 0$, then $\rho_i$ has vanishing components after $k$,
and so $v_{\rho_i}$ is determined by the $k$-th component. Since $C$ refines
the cutoff hyperplane $\log\alpha_k=0$, $h \in C^+$ and $q \in C$ imply
$(h)_k \ne 0$ and $(h)_k(q)_k \ge 0$. Thus
\begin{align}
    (h)_k(q)_k = \sum_i \lambda_i (h)_k(\rho_i)_k \ge0.
\end{align}
At least one summand is nonzero by the choice of $k$. Since the sum is nonnegative,
at least one summand must be strictly positive. Let $i$ be its index,
\begin{align}
    \lambda_i (h)_k(\rho_i)_k > 0,
\end{align}
and therefore
\begin{align}
    \theta(\lambda_i)
    = \theta\bigl((h)_k(\rho_i)_k\bigr)
    = v_{\rho_i}(e^h),
\end{align}
so the product in Eq.~\eqref{eq:appendix-leading-product} vanishes.

\emph{Locally finite sectors.---}

Through the monomial changes of coordinates,
\begin{equation}
  \label{eq:appendix-sector-coordinates}
  \alpha_i=\prod_{j=1}^n t_j^{-(u_j)_i},
  \qquad 0<t_j\le1,
\end{equation}
the integral over $C$ maps to the cube integral
\begin{equation}
  \label{eq:appendix-sector-integral}
  \begin{aligned}
  &\int_{\log\alpha\in C}\frac{\dd\alpha}{\alpha}\,
    \mathcal I^{\mathrm{ren}}(\alpha;\eps)\\
  &=\left|\det(u_1,\ldots,u_n)\right|
    \int_{(0,1]^n}\prod_{j=1}^n\frac{\dd t_j}{t_j}\\
  &\qquad\times\mathcal I^{\mathrm{ren}}
    \left(\prod_{j=1}^n t_j^{-u_j};\eps\right).
  \end{aligned}
\end{equation}
The integrand is $\mathcal{I}^{\rm ren}=\mathcal{J}^{\rm sing}+\mathcal{J}$.
The remainder $\mathcal{J}$ is the sum of the active counterterms excluded from
\eqref{eq:appendix-singular-sum}; these are individually locally finite
Euler integrands over the cube.
The cancellation in Eq.~\eqref{eq:appendix-leading-product} removes the leading
terms with vanishing tropicalization at $\eps=0$, including their full
regulator dependence. The resulting gain of a strictly positive power in
every sector variable at $\eps=0$ implies local finiteness by the
sector-decomposition argument of Ref.~\cite[Sec.~4.2]{Salvatori2024},
so the integrand can be expanded in $\eps$ under the integral sign.
In particular, each coefficient in the $\eps$-expansion of
$\mathcal I^{\rm ren}(t;\eps)$ is bounded by finite sums of terms
proportional to
\begin{align}
    |t^\nu \log(t)^\mu|,
    \label{eq:bound}
\end{align}
with $\nu \in \mathbb{R}^n_{>0}$ and $\mu \in \mathbb{Z}^n_{\ge 0}$;
the remaining regular sector factors are bounded on the cube.

\subsection{Inverting the renormalization map}

We now prove Eq.~\eqref{eq:reconstruction}.
We induce on the number of variables. In zero dimension the statement is immediate.
All cone sums below run over $\overline{\Sigma}^{\mathrm{div}}$, and we
suppress the regulator argument while retaining its full dependence.
In higher dimensions, rewrite the renormalization map
Eq.~\eqref{eq:sharp-face-density} as
\begin{equation}
  \mathcal I=\mathcal I^{\mathrm{ren}}
  -\sum_{\tau\ne\mathbf0}(-1)^{\dim\tau}v_\tau\,\mathcal I|_\tau.
\end{equation}
Using Eq.~\eqref{eq:homogeneous-extension}, we write each initial form as
the homogeneous extension of a section integrand for which
Eq.~\eqref{eq:reconstruction} holds by the inductive hypothesis:
\begin{equation}
  \label{eq:appendix-section-reconstruction}
  \mathcal I|_\tau(\alpha_\tau)
  =\sum_{\sigma\supseteq\tau}
    \chi_{\Pi_\tau\sigma}(\alpha_\tau)\,
    \mathcal I_\sigma^{\mathrm{ren}}(\alpha_\tau).
\end{equation}
Here the renormalized integrands are extended within $V_\tau$.
Indeed, the quotient fan of cofaces of $\tau$ in the full fan is complete,
pointed and simplicial,
and its divergent cones are precisely the projected divergent cofaces
$\Pi_\tau\sigma$. The greedy coordinate rule on $V_\tau$ retains
$J_\sigma^c\setminus J_\tau^c$, so its inherited sections are the same
$V_\sigma$. This argument uses the inherited fan and does not require the
restricted Newton polytope to be full-dimensional.

By the coherence relation~\eqref{eq:coherence} and the homogeneity of
nested initial forms, successive homogeneous extensions agree with direct
extension. The homogenizing factor therefore gives a combination of
renormalized integrands $\mathcal I_\sigma^{\mathrm{ren}}(\alpha)$,
while each indicator remains evaluated at $\alpha_\tau$.
We need to collect the coefficient of each and show that it matches
Eq.~\eqref{eq:reconstruction}.

Choose $\mathcal I_\sigma^{\mathrm{ren}}(\alpha)$, with
$\sigma\ne\mathbf0$, and let
$\operatorname{Rays}(\sigma)=\{\rho_1,\ldots,\rho_d\}$, where
$d=\dim\sigma$. Write
\begin{equation}
  \label{eq:appendix-reconstruction-coordinates}
  \log\alpha-\Pi_\sigma\log\alpha
  =\sum_{i=1}^d\lambda_i\rho_i.
\end{equation}
Its faces are $\tau=\operatorname{Cone}(\rho_i:i\in B)$,
labelled by subsets $B\subseteq\{1,\ldots,d\}$.
Thanks to the coherence relation~\eqref{eq:coherence},
\begin{equation}
  \Pi_\tau\log\alpha-\Pi_\sigma\log\alpha
  =\sum_{i\notin B}\lambda_i\Pi_\tau\rho_i.
\end{equation}
The remaining projected rays are linearly independent. Hence the
indicator supplied by the inductive step is
\begin{equation}
  \label{eq:appendix-projected-indicator}
  \begin{aligned}
  &\chi_{\Pi_\tau\sigma}(\alpha_\tau)\\
  &\quad=\mathbf1_{\{\Pi_\tau\log\alpha-\Pi_\sigma\log\alpha
                         \in\Pi_\tau\sigma\}}\\
  &\quad=\prod_{i\notin B}\theta(\lambda_i),
  \end{aligned}
\end{equation}
almost everywhere, with the empty product equal to $1$ when $\tau=\sigma$.
The inductive step therefore gives the coefficient of
$\mathcal I_\sigma^{\mathrm{ren}}(\alpha)$ as
\begin{equation}
  \label{eq:appendix-reconstruction-coefficient}
  -\sum_{\varnothing\ne B\subseteq\{1,\ldots,d\}}
    (-1)^{|B|}
    \prod_{i\in B}v_{\rho_i}(\alpha)
    \prod_{i\notin B}\theta(\lambda_i).
\end{equation}
Adding the missing empty-subset term gives
\begin{equation}
  \label{eq:appendix-reconstruction-product}
  \begin{aligned}
  &\sum_{B\subseteq\{1,\ldots,d\}}(-1)^{|B|}
    \prod_{i\in B}v_{\rho_i}(\alpha)
    \prod_{i\notin B}\theta(\lambda_i)\\
  &\qquad=\prod_{i=1}^d
    \bigl[\theta(\lambda_i)-v_{\rho_i}(\alpha)\bigr]=0.
  \end{aligned}
\end{equation}

To prove the last equality, work away from the set of measure zero $\bigcup_\rho V_{\mathrm{Cone}(\rho)}$, and choose
the last index $k$ in the order $\eta$ such that
$\lambda_i(\rho_i)_k\ne0$ for some $i$.
Such an index exists: otherwise all $\lambda_i$ vanish and
$\log\alpha\in\log V_\sigma$.
For each such $i$, the last nonzero coordinate of $\rho_i$ is $k$.
Coherence implies $(\Pi_\sigma\log\alpha)_k=0$, and therefore
\begin{equation}
  0<(\log\alpha_k)^2
  =\sum_i\lambda_i(\rho_i)_k\log\alpha_k.
\end{equation}
At least one summand is positive. For its index $i$,
\begin{equation}
  \theta(\lambda_i)
  =\theta\bigl((\rho_i)_k\log\alpha_k\bigr)
  =v_{\rho_i}(\alpha),
\end{equation}
so one factor in Eq.~\eqref{eq:appendix-reconstruction-product} vanishes.
Moving its empty-subset term to the other side shows that
Eq.~\eqref{eq:appendix-reconstruction-coefficient} equals
\begin{equation}
  \prod_{i=1}^d\theta(\lambda_i)=\chi_\sigma(\alpha).
\end{equation}
The coefficient of $\mathcal I^{\mathrm{ren}}$ is $1$, completing the
induction. 

\subsection{The remainder is zero}

The last ingredient is to prove that the remainder $\mathcal{R}$
integrates to zero, Eq. ~\eqref{eq:vanishing-remainder}.
Identical manipulations as those used to prove Eq.\eqref{eq:reconstruction} give
\begin{align}
    \mathcal{R}=\sum_{\sigma \ne \bf0}(-1)^{\mathrm{dim}(\sigma)+1}\chi^{-}_\sigma(\alpha) \mathcal{I}_\sigma^{\rm ren}(\alpha),
    \label{eq:remainderinversion}
\end{align}
the opposite cone indicator is now
\begin{align}
 \chi^-_\sigma(\alpha)=\prod_{i=1}^{\mathrm{dim}(\sigma)}\theta(-\lambda_i)
\end{align}
where as usual $y=\log \alpha=\Pi_\sigma y + \sum_i \lambda_i \rho_i$.
Set $u=\sum_i \lambda_i \rho_i \in W_\sigma$ and $s= \Pi_\sigma y \in S_\sigma$.
Using the inversion Eq.\eqref{eq:remainderinversion}, and expressing the renormalized integrands as homogeneous extensions of renormalized integrands on $V_\sigma$, we see that $\tau_\epsilon \mathcal{R}$ is a combination of integrands of the form
\begin{align}
    \psi(u)P(u) g(s),
    \label{eq:remaindercoeff}
\end{align}
where $\psi(u)$ is an indicator of a cone in $W_\sigma$, $P(u)$ is a polynomial and $g(s)$ is a function that falls exponentially at infinity (by the same bound \eqref{eq:bound} which guaranteed local finiteness of the renormalized integrands).
We need to show that the regularized integral, with respect to the order $\eta$, of an expression of the form \eqref{eq:remaindercoeff} is zero.
The basic phenomenon is that
\begin{align}
    \mathrm{Reg}\int_0^\infty y^k dy = \mathrm{Reg} \int_{-\infty}^0 y^k dy = 0,
    \label{eq:basic}
\end{align}
for $k\ge0$.

Relabel variables so that $\eta=(1,2,\dots,n)$. We will show that when integrating in the order $y_1,y_2, \dots , y_n$ an expression of the form $F(u) G(s)$, with $F(u)$ a piecewise polynomial and $G(s)$ an exponentially decaying function, at each step we produce an expression of the same type. 
This is the second place where the choice of sections $V_\sigma$ becomes essential to our approach.
Applying the coordinate functionals on the vectors $u$ and $s$ we obtain the triangular structure,
\begin{align}
    u_i &= y_i, \quad s_i = 0  \quad &i \in J_\sigma^c \\
    u_j &= \sum_{i \in J_\sigma^c, i > j} a_{j,i} y_i, \quad s_j = y_j-u_j \quad &j\in J_\sigma. 
    \label{eq:triangular}
\end{align}
Note how $u_j$ must be a linear combination of the later functionals $y_i$ by definition of $J_\sigma$ and $J_\sigma^c$.

When we begin the integration, the normal factor of the integrand is $\bf1_C$, the indicator of a polyhedral cone $C=-\sigma + S_\sigma$. 
We can use \eqref{eq:triangular} to define a linear change of variables from $y_1,\dots,y_n$ to $u_i, i \in J_\sigma^c$ and $s_j, j \in J_\sigma$. In the new coordinates $C$ is a cylinder, that is a polyhedral cone in the $u_i$ coordinates times a vector space in the $s_j$ coordinates. Its projection in a subspace spanned by a single $u_{i'}$ coordinate and any number of $s_j$ coordinates is also a cylinder: either a line or a half-line in $u_{i'}$ times the surviving vector space in $s_j$ coordinates.

When integrating in the order $y_1, y_2, \dots ,y_n$ two things can happen depending on whether 
the active variable is $y_j$ with $j \in J_\sigma$ or $y_i$ with $i \in J_\sigma^c$.

In the first case, the normal variable $u$ does not depend on $y_j$, so integrating in $y_j$ with fixed $y_i$, $i>j$, is equivalent to integrating in $s_j$. $G(s)$ decays exponentially, so the integral is convergent and equivalent to ordinary integration.
In ordinary integration we can shift by $\sum_{i \in J_\sigma^c, i > j} a_{j,i} y_i$. 
\begin{align}
    \mathrm{Reg}_{y_j} &\int_\mathbb{R} F(u)G(s) dy_j = \int_\mathbb{R} F(u)G(s) dy_j 
    \\&= F(u)  \int_\mathbb{R} G(s) ds_j.
\end{align}

In the second case, $y_i=u_i$, the surviving section variables $s_j$ have $j>i$ (or they would have been integrated already as above) and so depend only on later integration variables,
\begin{align}
    \mathrm{Reg}_{y_i} \int_\mathbb{R} F(u) G(s)  dy_i = G(s)\mathrm{Reg}_{u_i} \int_\mathbb{R} F(u) du_i.
\end{align}
Each integration in a normal direction $u_j$ is 
\begin{align}
    \mathrm{Reg} \int_{a(x)}^{b(x)} u^k du = \frac{b(x)^{k+1}-a(x)^{k+1}}{k+1},
\end{align}
either endpoints may be $\infty$, in which case the corresponding term is dropped on the right hand side.
In all cases we are left with a piecewise polynomial in the remaining variables. 
When we encounter the last normal variable, the integration is either over $\mathbb{R}$ or over $\pm\mathbb{R}_{\ge 0}$, 
so it vanishes by Eq.~\eqref{eq:basic}.

We conclude by noting that the same argument shows why regularized integration of the $\epsilon$ expansion of the scaleless integrals is also $0$.
We used this to claim that
\begin{align}
    \mathrm{Reg}_{\eta_\sigma} \int_{V_\sigma} \frac{d\alpha_{J_\sigma}}{\alpha_{J_\sigma}} \tau_\epsilon \mathcal{I}|_\tau=0, \quad \sigma\subsetneq\tau
\end{align}
One represents such terms as homogeneous extensions from their own section $V_\tau$, where the inversion \eqref{eq:reconstruction} holds.
The expansion in $\epsilon$ is then again of the same shape as \eqref{eq:remaindercoeff}, so it vanishes in regularized integration.

\end{document}